\documentclass[10pt,letterpaper]{article}
\usepackage[top=0.85in,left=2.75in,footskip=0.75in]{geometry}

\usepackage{amsmath,amssymb}

\usepackage{changepage}

\usepackage{textcomp,marvosym}

\usepackage{cite}

\usepackage{nameref,hyperref}

\usepackage[right]{lineno}

\usepackage[nopatch=eqnum]{microtype}
\DisableLigatures[f]{encoding = *, family = * }

\usepackage[table]{xcolor}

\usepackage{array}

\usepackage{listings}
\newcolumntype{+}{!{\vrule width 2pt}}

\newlength\savedwidth

\raggedright
\usepackage[aboveskip=1pt,labelfont=bf,labelsep=period,justification=raggedright,singlelinecheck=off]{caption}

\makeatletter
\renewcommand{\@biblabel}[1]{\quad#1.}
\makeatother

\usepackage{lastpage,fancyhdr,graphicx}
\usepackage{epstopdf}
\fancyheadoffset[L]{2.25in}
\fancyfootoffset[L]{2.25in}
\usepackage{xspace}
\newcommand{\eop}{\texttt{edgeofpy}\xspace}
\newcommand{\code}[1]{\texttt{#1}}

\newif\ifembedfigs\embedfigstrue
\newcommand{\fig}[2][\linewidth]{\ifembedfigs\IfFileExists{figures/#2}%
  {\includegraphics[width=#1]{figures/#2}}%
  {\fbox{\parbox{0.9\linewidth}{\centering\vspace{1cm}Figure to come:
  \texttt{\detokenize{#2}}\vspace{1cm}}}}\fi}

\begin{document}
\vspace*{0.2in}

\begin{flushleft}
{\Large
\textbf{edgeofpy: A Python toolbox for measuring the distance to criticality in brain dynamics}
}\\
Short title: "edgeofpy: A Python toolbox for measuring brain criticality"
\newline
\\
Jordan O'Byrne\textsuperscript{1,2*} and Karim Jerbi\textsuperscript{1,2} 
\\
\bigskip
\textbf{1} Department of Psychology, Université de Montréal, Montreal, QC, Canada. \\
\textbf{2} MILA, Université de Montréal, Montreal, QC, Canada.
\\
\bigskip
* Corresponding author. Email: jordan.obyrne@umontreal.ca
\end{flushleft}

\section*{Abstract}

The hypothesis that the brain operates near a critical point, poised between order and disorder, has motivated many ways of measuring how close neural activity lies to such a transition. These measures come from separate traditions (neuronal avalanches, the edge of chaos, the edge of synchrony, covariance-based stability and maximum-entropy models), and each has its own software, conventions and pitfalls, which makes results hard to compare and easy to misread. Here we present edgeofpy, an open-source Python package that implements these measures with a common interface. We validate each family on models with known transitions and show where the measures locate them. We then examine the reliability of a widely used avalanche measure, the deviation from criticality coefficient (DCC), and show that it is biased upward when few avalanches are available and depends on the range over which exponents are fitted. In Neuropixels recordings of spontaneous activity in mouse cortex, population avalanches defined by a threshold on the population spike count followed power laws over two to four decades, with exponents close to the scaling relation (DCC 0.11–0.18). The conventional definition, based on the mean inter-spike interval, gave distributions consistent with independent spiking. In EEG recorded during propofol sedation, measures from different families changed in different directions. On sensor data, avalanche sizes were limited by the number of channels and durations were not scale-free. These results illustrate both what the measures can show and the checks needed to interpret them. edgeofpy is available on PyPI under the Apache-2.0 license, with documentation and examples that reproduce the validation figures.

\clearpage
\newgeometry{top=0.85in,left=1in,right=1in,footskip=0.75in}

\section*{Introduction}

Criticality has emerged as a promising mathematical and conceptual framework for describing brain dynamics and its alterations in diverse brain states and clinical populations \cite{hengen2025, gervais2023scoping, obyrne2022, zimmern2020brain, cocchi2017, hesse2014self}.  A system resides at a critical point when it is finely balanced at the tipping point (or edge) between two qualitatively distinct modes, or \textit{phases}, of its behaviour. Many types of critical point exist, according to the particular phase transition at play. In the brain, the most studied are \textit{avalanche criticality}, between activity that spreads and activity that dies out \cite{beggs2003, friedman2012, ma2019, sethna2001}; the \textit{edge of chaos}, between chaotic and regular dynamics \cite{langton1990computation, toker2022, maschke2024critical}; the \textit{edge of instability}, between linearly stable and unstable dynamics \cite{solovey2015, dahmen2019, sooter2026}; the \textit{edge of synchrony}, between synchronous and asynchronous oscillations \cite{kitzbichler2009, lee2017, kim2019criticality}; and the transitions between the phases of the maximum-entropy (Ising) model \cite{schneidman2006, ezaki2020closer}. Although some of these critical points may overlap in certain systems, they are distinct in general and should not be conflated.

Whereas the early years of brain criticality research were dominated by the question of whether or not brain dynamics operate in the vicinity of a critical point \cite{beggs2003, bedard2006does, dehghani2012avalanche, beggs2012, touboul2010can}, more recently, in light of mounting evidence that brain dynamics 
are in fact near-critical \cite{priesemann2014, tomen2014marginally, fagerholm2015cascades, arviv2015near, hahn2017spontaneous, atasoy2017connectome, clawson2017adaptation, fekete2018critical, ma2019cortical, wilting2019between, hahn2010neuronal, ribeiro2010spike, habibollahi2023critical, priesemann2013neuronal, fosque2021, ezaki2020closer}, there has been growing interest in the question of exactly \textit{how critical} it is — the distance to criticality — particularly for comparing different brain states or clinical populations \cite{obyrne2022, liu2023distance, harris2024tracking, yellin2026cortical, toker2022, fagerholm2015cascades, muller2025critical, maschke2024critical, mcgregor2024failure}. 

However, computational tools for measuring distances to criticality from brain signals have been scattered — dispersed in different code repositories and coding languages, or ciphered in the methods sections and supplementary materials of disparate papers. Some packages exist that each cover one family or one data type: avalanche propagation in EEG (pyAvalanches) \cite{marzulli2026pyavalanches}, avalanche and network metrics for MEA spikes (Cascade) \cite{avila2026cascade}, oscillation-based biomarkers (CrocoPy) \cite{myrov2026crocopy}, power laws and shape collapse in Matlab (NCC) \cite{marshall2016analysis}, subsampling-invariant branching measures (Mr. Estimator) \cite{spitzner2021}, or criticality-related complexity indices (Neurokit2) \cite{makowski2021}, but to date, no such package measures the edges of chaos, instability or synchrony, or the phase transitions of the Ising model, nor is there a package that covers more than a single criticality type.

We introduce \eop, a Python package that brings five families of measures together under one framework for both continuous and spike data, validates each against models with known critical points, and builds in checks against common pitfalls. In this paper, we lay out the design and use of \eop, present the validations on synthetic models, and provide two examples of real-data applications (mouse spiking data and human EEG under propofol infusion). We then go over some pitfalls of avalanche measures on sensor arrays, and recommend best practices. Documentation including a user guide and worked examples are available online, and all analyses in this paper can be run from online code \cite{obyrne2026paper} and freely available datasets.

\section*{Design and implementation}

\begin{figure}[!h]
\fig{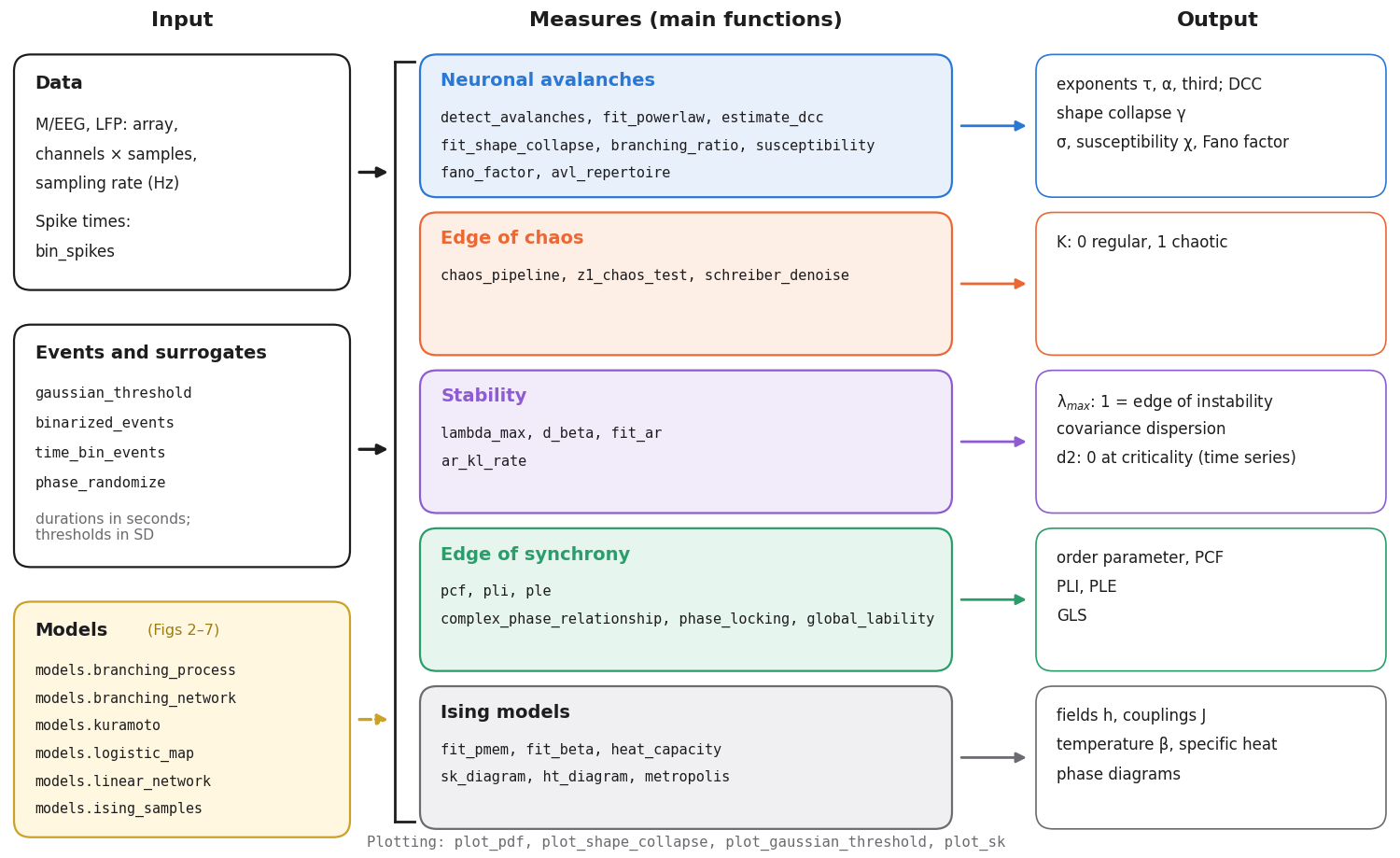}
\caption{\textbf{Overview of \eop.} Input: multichannel recordings as an
array (channels $\times$ samples) with their sampling rate, or spike times
converted to counts (\code{bin\_spikes}); events are detected beyond a
threshold, by default where the amplitude distribution departs from a
Gaussian (\code{gaussian\_threshold}). Measures: the main functions of each family.
Output: the quantities they return. The \code{models} module simulates
systems with known critical points, used to validate the measures
(Figs~\ref{fig2}–\ref{fig7}).}
\label{fig1}
\end{figure}

\subsection*{Structure}

\eop is pure Python, depending only on NumPy, SciPy, Matplotlib and \code{powerlaw} version $\geq$2.0 \cite{alstott2014}. . The package includes 321 tests that are run automatically on GitHub Actions. \eop has a deliberately simple, function-based design; each metric is a single function that takes NumPy arrays (channels $\times$ samples) and returns numbers or dictionaries, with no classes or objects to set up and few internal layers between the call and the computation. The code of each metric can therefore be read alongside the method it implements, cited in its documentation, and the code can be easily adapted for bespoke analyses or improved through a pull request. Metrics are organized into one module per criticality type (\code{avalanche}, \code{chaos}, \code{stability}, \code{synchrony} and \code{ising}), with an additional module for synthetic models (\code{models}).

\subsection*{Neuronal avalanches}

Avalanche criticality measures are implemented in the \code{avalanche} module and mostly begin with the detection of neuronal avalanches using the \code{detect\_avalanches} function. Neuronal avalanches are cascades of neuronal activations, or \textit{events}. These events can be single spikes \cite{priesemann2014} or deflections of a continuous signal beyond a parametrically defined threshold \cite{beggs2003, shriki2013}. In the latter case, continuous signal (such as EEG, MEG or LFP) is discretized within the \code{detect\_avalanches} function using \code{binarized\_events}. Following \cite{shriki2013, varley2020, maschke2024critical}, the default threshold (\code{threshold='gaussian'}) is the signal amplitude at which the pooled $z$-scored amplitude distribution departs from a fitted Gaussian by more than a factor \code{tol=2}. For both spikes and continuous signal, avalanche detection (\code{detect\_avalanches}) also requires the choice of a time bin \cite{beggs2003}. \eop adopts the interval method of avalanche definition \cite{benayoun2010avalanches, jannesari2020stability}, whereby events belong to a same avalanche if they are separated by less than the time bin. The time bin is therefore named the \textit{maximum inter-event interval} \code{max\_iei}.

Neuronal avalanches constitute evidence of criticality (of the avalanche type) when they show scale-invariant (i.e. fractal) behaviour \cite{sethna2001}. Power laws of the form $f(x) = a x^k$ are the mathematical definition of scale invariance. Power-law distributions appear as a straight line when plotted in double logarithmic space, with the slope given by the exponent $k$. The avalanche distributions that are usually tested for power-law behaviour are the avalanche size (number of events), duration, and the mean size by duration \cite{friedman2012}. Sizes and durations are extracted by \code{detect\_avalanches}, and these can be entered as lists into \code{fit\_powerlaw}. This function calls on code from the \code{powerlaw} package for maximum-likelihood fitting and returns the exponent for the best-fit power law, as well as estimates of the goodness of fit of the power law versus other heavy-tailed distributions \cite{clauset2009, alstott2014}. The size-by-duration exponent $1/ \sigma \nu z$, often referred to as the 'third' exponent, is estimated with the separate function \code{fit\_third\_exponent}. In critical systems, these exponents are known as \textit{critical exponents} and they take on specific values for specific classes of systems, known as \textit{universality classes} \cite{sethna2001}. The empirical exponents can thus be used as evidence of criticality when a certain universality class is expected \cite{beggs2003} — although the universality class of the brain is still unclear \cite{girardi2021brain, yaghoubi2018neuronal}. In the absence of a hypothesis about the universality class, the power-law behaviour already provides preliminary evidence of some class of criticality.

Power law behaviour in avalanche statistics can also occur in non-critical processes however \cite{touboul2010can, touboul2017}, therefore the demonstration of power laws in these statistics should be buttressed by more stringent tests, such as the crackling noise relation and shape collapse \cite{sethna2001, friedman2012}. These tests apply across a wide range of universality classes \cite{munoz1999avalanche}. The crackling noise scaling relation predicts that the exponents for the size ($\tau$), duration ($\alpha$) and size by duration ($1/\sigma \nu z$) distributions should relate as $(1 - \alpha) / (1 - \tau) = 1/ \sigma \nu z$  for critical processes. Deviation from this relation is measured by the \textit{deviation from criticality coefficient} (DCC) \cite{ma2019}, which can be calculated with \code{dcc}. Alternatively, the combined process of fitting the three avalanche distributions and computing DCC can be run with \code{estimate\_dcc}, which also provides options for fixed or automatic ranges, a fixed number of avalanches, bootstrap confidence intervals, and warnings when a range spans less than one order of magnitude (or \textit{decade}) or holds fewer than $100$ avalanches.

Like avalanche size and duration, the shape of avalanches as they grow and recede, i.e. their temporal profile, is also scale-invariant. Therefore, large and small avalanches should neatly 'collapse' onto one another when properly rescaled \cite{friedman2012, marshall2016analysis, fagerholm2015cascades}. Furthermore, the crackling noise scaling relation extends to the scaling exponent $\gamma$ of the shape collapse as $(1 - \alpha) / (1 - \tau) = 1/ \sigma \nu z = 1 + \gamma$. Like the DCC, the error of this relation provides another estimate of the deviation from avalanche criticality, which we may call DCC$_{collapse}$. Importantly, the error taken from the comparison of $\gamma$ with $\tau$ and $\alpha$ is a stronger test of criticality than the error from comparing with $1/ \sigma \nu z$, because $1/ \sigma \nu z = 1 + \gamma$ will be true for any process where avalanche shapes are maintained across scales. DCC$_{collapse}$ returns the former error. Both DCC$_{collapse}$ the exponent $\gamma$ can be obtained with \code{fit\_shape\_collapse}, which takes the list of detected avalanches from \code{detect\_avalanches} as input. The following is a basic script for calculating DCC and DCC$_{collapse}$:

\begin{lstlisting}
import numpy as np
import matplotlib.pyplot as plt
import edgeofpy as eop

s_freq = 1000
max_iei = 0.010
avalanches, _, events, _ = eop.detect_avalanches(data, s_freq,
                                                 max_iei=max_iei)
sizes = np.array([a['size'] for a in avalanches])
durations = np.array([a['dur_bin'] for a in avalanches])
print(f'{len(avalanches)} avalanches; largest: {sizes.max()} events, '
      f'longest: {durations.max()} bins')

res = eop.estimate_dcc(sizes, durations, n_boot=200, xmin_sensitivity=True,
                       rand_seed=0)
print(f"tau = {res['tau']:.3f}, alpha = {res['alpha']:.3f}, "
      f"third = {res['third']:.3f}")
print(f"DCC = {res['dcc']:.3f}, 95% CI {np.round(res['dcc_ci'], 3)}")
print(f"signed deviation = {res['dcc_signed']:.3f}, "
      f"95% CI {np.round(res['dcc_signed_ci'], 3)}")
print(f"DCC with xmin halved or doubled: {np.round(res['dcc_xmin_range'], 3)}")

collapse = eop.fit_shape_collapse(avalanches, tau=res['tau'],
                                  alpha=res['alpha'])
print(f"gamma = {collapse['gamma']:.3f}, "
      f"(alpha - 1) / (tau - 1) - 1 = "
      f"{(res['alpha'] - 1) / (res['tau'] - 1) - 1:.3f}, "
      f"DCC (collapse) = {collapse['dcc_collapse']:.3f}")

fig, (ax1, ax2) = plt.subplots(1, 2, figsize=(10, 4))
eop.plot_shape_collapse(collapse, collapsed=False, bin_dur=max_iei, ax=ax1,
                        colorbar=False)
eop.plot_shape_collapse(collapse, ax=ax2)
\end{lstlisting}

Several other measures of avalanche criticality are implemented in the \code{avalanche} module, including the branching ratio \cite{beggs2003, priesemann2014}, susceptibility \cite{fosque2021} and the Fano factor \cite{wilting2019between}. The predicted values at criticality for these and other implemented measures can be found in Table~\ref{tab:critical}. \eop also offers plotting functions for avalanche distributions (\code{plot\_pdf} and \code{plot\_cdf}), shape collapse (\code{plot\_shape\_collapse}) and the Gaussian fit for thresholding (\code{plot\_gaussian\_threshold}). 

\begin{table}[!ht]
\centering
\caption{\textbf{Measures in \eop and their values at criticality.}}
\label{tab:critical}
\begin{tabular}{>{\raggedright\arraybackslash}p{0.26\linewidth}>{\raggedright\arraybackslash}p{0.46\linewidth}>{\raggedright\arraybackslash}p{0.18\linewidth}}
\hline
Measure & Description & Critical value \\
\hline
\multicolumn{3}{l}{\textit{Neuronal avalanches}} \\
DCC (\code{dcc}, \code{estimate\_dcc}) & Deviation of the third exponent
from $(\alpha-1)/(\tau-1)$, the crackling-noise scaling relation
\cite{ma2019} & 0 \\
Shape collapse DCC (\code{dcc\_collapse}) & Deviation of $\gamma+1$ from
$(\alpha-1)/(\tau-1)$ & 0 \\
Branching ratio $\sigma$ (\code{branching\_ratio},
\code{avl\_branching\_ratio}) & Mean number of events in the next time bin
per event \cite{beggs2003} & 1 \\
Susceptibility $\chi$ (\code{susceptibility}) & $N$ times the variance of
the fraction of active units \cite{fosque2021} & $\to \infty$\\
Fano factor (\code{fano\_factor}) & Variance over mean of event counts in
windows of fixed length & $\to \infty$\\
\multicolumn{3}{l}{\textit{Edge of chaos}} \\
0–1 test $K$ (\code{z1\_chaos\_test}, \code{chaos\_pipeline}) & Statistic
near 0 for regular and near 1 for chaotic signals
\cite{gottwald2004,toker2022} & Transition from 0 to 1 \\
\multicolumn{3}{l}{\textit{Stability}} \\
$\lambda_{\max}$ (\code{lambda\_max}) & Largest eigenvalue of the
effective connectivity, inferred from the dispersion of covariances
\cite{dahmen2019} & 1 (stable below) \\
  $\Delta$ (\code{lambda\_max})& Normalized covariance dispersion \cite{dahmen2019}&$\to \infty$\\
$d_2$ (\code{d\_beta}) & Kullback-Leibler divergence rate from the
fitted AR model to the nearest critical AR model \cite{sooter2026} & 0 \\
\multicolumn{3}{l}{\textit{Edge of synchrony}} \\
PCF (\code{pcf}) & $N$ times the variance of the Kuramoto order parameter,
in the frame rotating with the oscillators & $\to \infty$\\
Phase-locking intervals (\code{phase\_lock\_interval}) & Durations of
phase locking between pairs of signals \cite{kitzbichler2009} & Power-law
distributed \\
GLS (\code{global\_lability}) & Squared change in the number of
phase-locked pairs over a time lag \cite{kitzbichler2009} & Power-law
distributed \\
\multicolumn{3}{l}{\textit{Ising models}} \\
Heat capacity (\code{heat\_capacity}) & Variance of the energy of the
fitted model \cite{schneidman2006} & $\to \infty$\\
Phase diagrams (\code{sk\_diagram}, \code{ht\_diagram}) & Position of the
fitted model among the paramagnetic, ferromagnetic and spin-glass phases
\cite{sherrington1975,ezaki2020closer} & On a phase boundary \\
\hline
\end{tabular}
\end{table}

\subsection*{Edge of chaos}

Measures relative to the edge of chaos are included in the \code{chaos} module. Chaos describes the property of systems where a small change in the initial conditions results in a large change in the resulting behaviour. The edge of chaos \cite{langton1990computation} is the point in a system's parameter space where dynamics are almost chaotic. It can be thought of as the point where a small change in initial conditions results in an equally small change in long-term behaviour. Meanwhile, in systems with regular dynamics, small changes are damped and have no long-term impact. Previous versions of \eop stored edge-of-stability measures in the \code{chaos} module, since in many models the loss of stability of the quiescent state coincides with the onset of chaos \cite{sompolinsky1988chaos}, but this is not generally the case, and so measures for either transition are now organized in separate modules.

Currently, \eop offers a single edge-of-chaos measure, the modified 0-1 chaos test  (\code{z1\_chaos\_test}) \cite{toker2022}, which takes a single continuous signal and outputs a value $K$ between $0$ and $1$, where values greater than $0$ are indicative of chaos. The function \code{chaos\_pipeline} runs \code{z1\_chaos\_test} with additional Schreiber denoising and min-max downsampling, following \cite{gottwald2004, gottwald2009, toker2022}.

\subsection*{Edge of stability}

Measures of the edge of stability are found in the \code{stability} module. The edge of stability is the boundary at which the steady state of a network loses linear stability: the largest eigenvalue of its effective connectivity, $\lambda_{max}$, approaches 1, so that perturbations decay ever more slowly and fluctuations and covariances grow \cite{dahmen2019}. The function \code{lambda\_max} infers $\lambda_{max}$ from the dispersion of covariances, with a bias correction, with $1$ marking the edge of linear stability \cite{dahmen2019}. $\lambda_{max}$ requires an estimate $N$ of the number of units in the underlying population. In the absence of this estimate, the normalized covariance dispersion $\Delta$ can still provide a model-free comparator of the distance to instability between two conditions, as $\Delta$ increases monotonically with $\lambda_{max}$ at fixed $N$.

Another recent measure, $d_2$, is also implemented with \code{d\_beta}, in which an autoregressive (AR) model is fitted to a single-channel time series, and $d_2$ is the smallest Kullback-Leibler divergence rate from the fitted AR model to an AR model of order 2 in the basin of attraction of  scale-invariant fixed point of the temporal renormalization group \cite{sooter2026}. A $d_2$ of 0 is indicative of criticality.

\subsection*{Edge of synchrony}

The edge of synchrony, is the boundary between synchronous and asynchronous collective oscillations in a system of coupled oscillators, of which the Kuramoto model is the emblematic example \cite{kuramoto1984}. The \code{synchrony} module implements several measures related to the edge of synchrony, including the pair correlation function (PCF) \cite{yoon2015critical, kim2019criticality}, the global lability of synchronization (GLS) \cite{kitzbichler2009}, the phase lag index (PLI) and the phase-lag entropy (PLE) \cite{lee2019relationship}. Of these, only the PCF is predicted to peak at the edge of synchrony.

\subsection*{Ising models}

The Ising model is a well-studied model from statistical physics simulating networks of coupled binary nodes. Under a change of the mean or standard deviation of the coupling weight distribution, the model expresses three phases (paramagnetic, ferromagnetic and spin glass) separated by critical phase transitions \cite{fischer1993spin, beggs2012}. The Ising model is equivalent to the pairwise maximum entropy model (PMEM) \cite{schneidman2006}, and can thus be inferred with maximum entropy methods. \eop offers code for fitting the PMEM from multichannel data by pseudo-likelihood estimation, fitting either fields and couplings (\code{fit\_pmem}) or the inverse temperature (\code{fit\_beta}). Phase diagrams can be drawn by sweeping through parameter space following \cite{ezaki2020closer} using \code{sk\_diagram}. Metropolis sampling and heat capacity calculation are also available.

\subsection*{Systems with known critical points}

\eop includes a suite of models with known critical exponents in the \code{models} module. These include the critical branching process and network \cite{zapperi1995, haldeman2005}, Kuramoto models \cite{kuramoto1984}, the logistic map, linear networks with a chosen spectral radius, and an Ising sampler.

\section*{Results}

\subsection*{Validation on models with known critical points}

To test the validity of the code, we ran \eop's criticality measures on models with known critical points from the \code{models} module. All tested functions yielded the expected results.

\begin{figure}[!h]
\fig{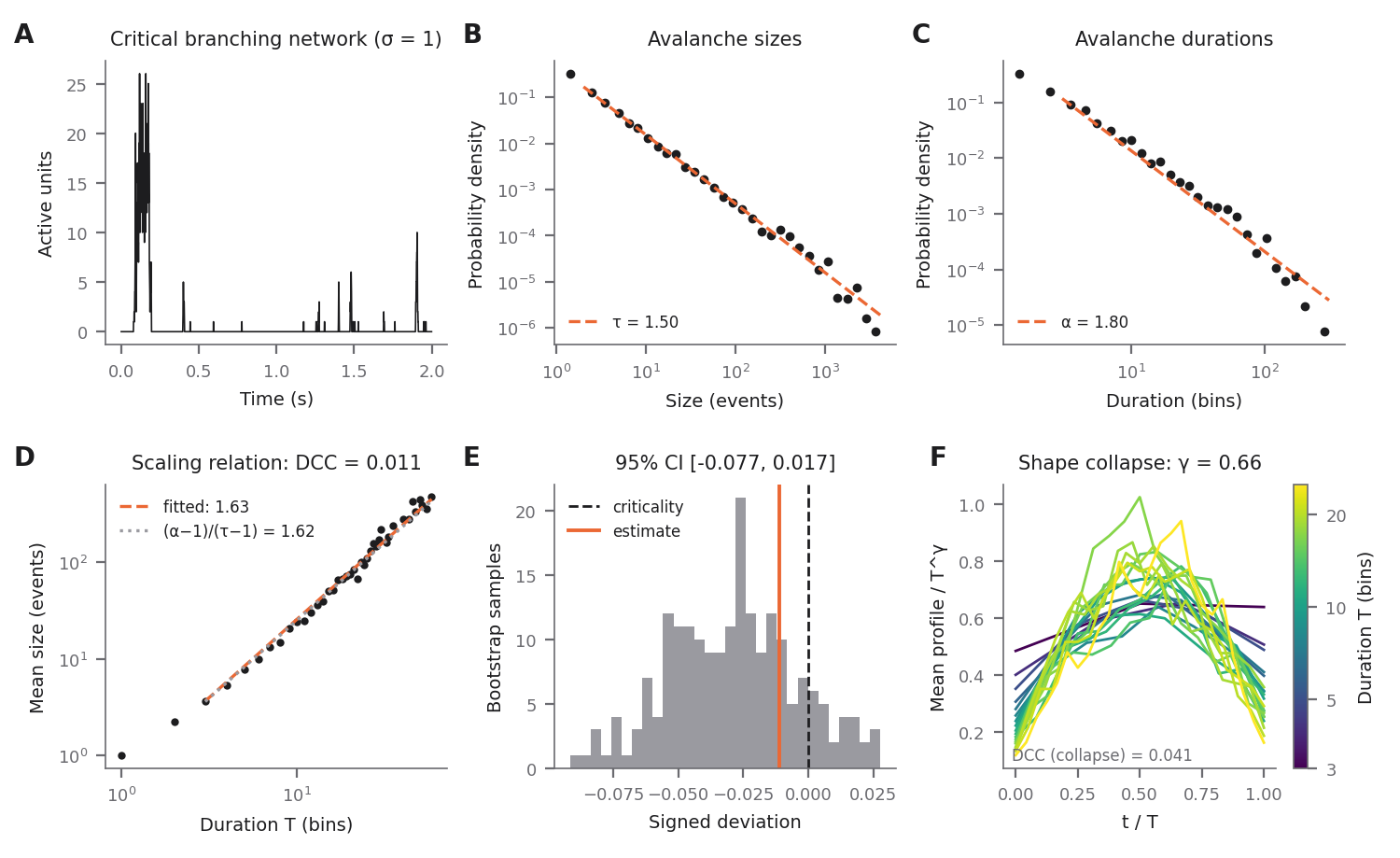}
\caption{\textbf{Avalanche analysis of a critical branching network.}
Branching network of 1,000 units at its critical point ($\sigma=1$), pooled
into 32 channels, 300,000 time steps of 1~ms
(\code{models.branching\_network}); avalanches detected with a 1-ms bin
(2,709 avalanches). A: Total activity during the first 2~s. B,C: Size and
duration distributions with power laws fitted from the automatically
chosen lower bounds (\code{estimate\_dcc}). D: Mean size as a function of
duration with the fitted third exponent (dashed) and the exponent predicted
from $\tau$ and $\alpha$ (dotted). E: Bootstrap distribution (200
resamples) of the signed deviation $(\alpha-1)/(\tau-1)-$ $1/ \sigma \nu z$.
F: Average avalanche profiles rescaled by the fitted $\gamma$
(\code{plot\_shape\_collapse}); DCC (collapse) $=|\gamma+1-(\alpha-1)/(\tau-1)|$.
Gallery example \code{plot\_01\_avalanches.py}.}
\label{fig2}
\end{figure}

In order to test the avalanche criticality measures, we simulated a critical branching network (\code{models.branching\_network}) with 1,000 units pooled into 32 channels. The branching parameter was set to $\sigma=1$ and the network was run for 300,000 steps (Fig. \ref{fig2}A). A total of 2,709 avalanches were detected. Power laws were fit to the avalanche distributions using automatic ranges (sizes $\geq 2$, durations $\geq 3$ bins). Power laws were preferred over an exponential distribution (sizes: likelihood ratio $R=20.7$, $p<10^{-90}$, Fig. \ref{fig2}B; durations: $R=7.3$, $p<10^{-12}$, Fig. \ref{fig2}C). The avalanche size exponent exactly matched the expected mean-field value ($\tau = 1.50$), and the other two exponents were slightly below the expected value of $2$ ($\alpha = 1.80$, $1 / \sigma \nu z = 1.63$). This is likely due to the finite size of the network. Nonetheless, the DCC remained small (DCC $= 0.011$, 95\% CI $[0.003, 0.077]$, Fig. \ref{fig2}D). The 95\% confidence intervals for the signed DCC (see \textit{Reliability of the deviation from criticality coefficient}) were consistent with zero ($[-0.077, 0.017]$) (Fig. \ref{fig2}E). DCC was found to be sensitive to fitting ranges even on ideal data; halving or doubling the fitting range inflated the DCC to as much as $0.398$. Shape collapse over 3–35 bins (Fig. \ref{fig2}F) yielded a scaling exponent of $\gamma = 0.66$, below the mean-field value, but again the scaling relation was satisfied (DCC$_{collapse} = 0.041$). Lastly, the branching ratio was measured as $1.004$, in agreement with the expected value of $1$.

\begin{figure}[!h]
\fig{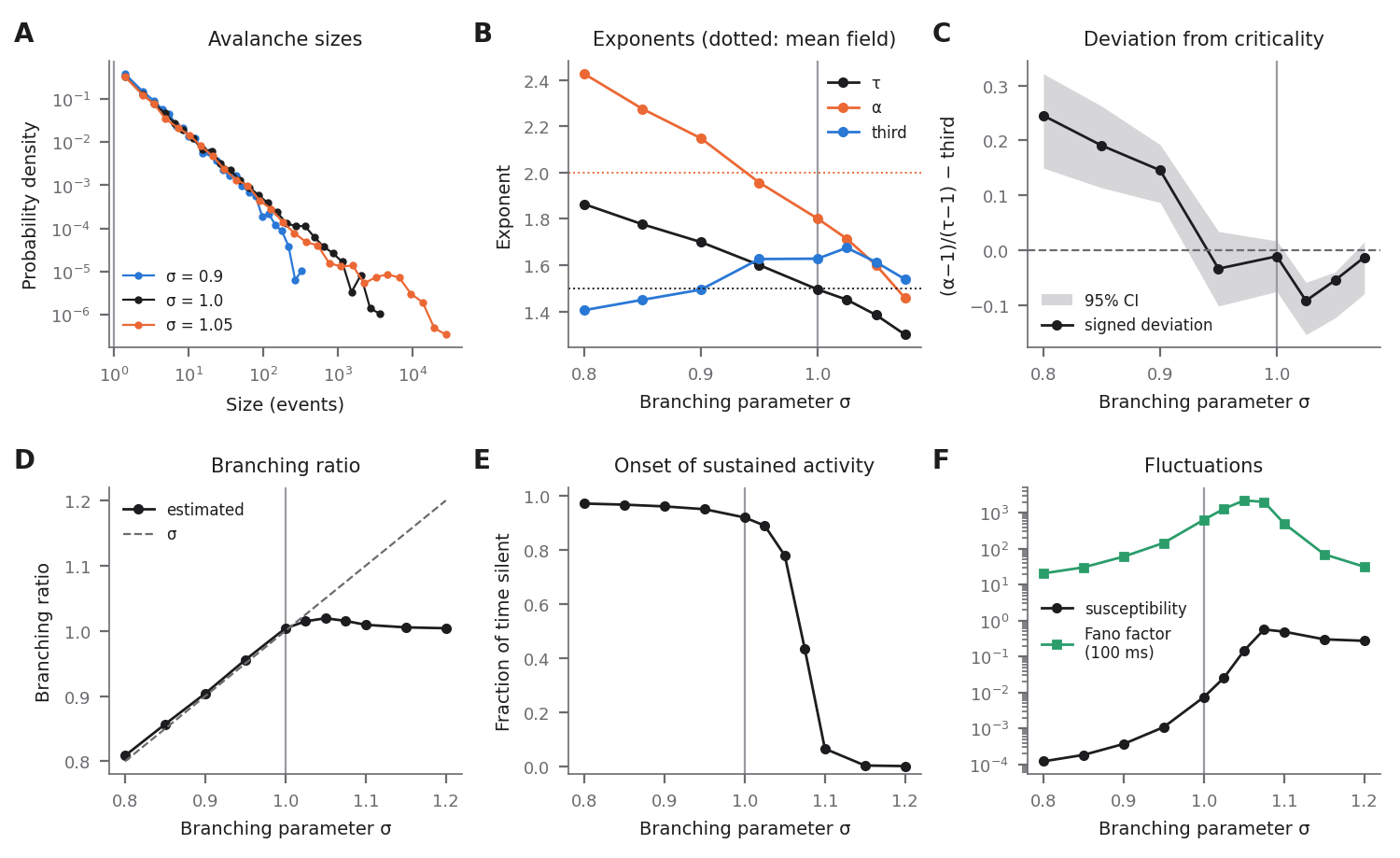}
\caption{\textbf{Avalanche measures across the critical point of a
branching network.} Network as in Fig~\ref{fig2}, with branching parameter
$\sigma$ from 0.8 to 1.2; grey line, $\sigma=1$. A: Size distributions
below, at and above the critical point. B: Size ($\tau$) and duration
($\alpha$) exponents and the third exponent, fitted over fixed ranges
(sizes $\geq2$, durations $\geq3$ bins) when at least 500 avalanches were
detected; dotted, mean-field values. C: Signed deviation from the
crackling-noise relation with 95\% bootstrap CI (100 resamples).
D: Branching ratio; dashed, identity. E: Fraction of time without
activity. F: Susceptibility and Fano factor of the number of events in
100-ms windows. Gallery example \code{plot\_03\_criticality\_sweep.py}.}
\label{fig3}
\end{figure}

Sweeping across different branching ratios ($\sigma = 0.8$ – $1.2$) in the same critical branching network, power law behaviour was degraded (Fig. \ref{fig3}A) and exponents fell away (or further away) from the mean-field values (Fig. \ref{fig3}B). Signed DCC (DCC$_{signed}$) was estimated with fixed ranges (sizes $\geq2$, durations $\geq3$) for comparison. DCC$_{signed}$ was $\geq + 0.245$ at $\sigma \leq 0.8$, and was consistent with $0$ at $\sigma=0.95$–$1$. Above $\sigma=1$, DCC$_{signed}$ dipped away from $0$ ($-0.092$ at $\sigma=1.025$), then unexpectedly returned close to $0$ at higher $\sigma$ ($-0.013$ at $\sigma=1.075$). There, activity is partly self-sustained, and the size distribution has a second peak of bursts of $10^3$–$10^5$ events (Fig.~\ref{fig3}A) that end only by chance in the finite network; they flatten $\tau$ and $\alpha$ together (Fig.~\ref{fig3}B), so their deviations cancel. This emphasizes the importance of checking for power laws before applying the DCC, as exponents fit from non-power-law distributions can create spuriously low DCC. Meanwhile, the branching ratio followed $\sigma$ below $1$ (0.809 at 0.8, 1.004 at 1), but saturates near $1$ above it (Fig.~\ref{fig3}D). This is explained by a saturation of network activity above $\sigma \approx 1.05$ (Fig.~\ref{fig3}E), such that every event is still followed by a single event on average. Thus, a branching ratio close to $1$ does not distinguish critical from supercritical dynamics \cite{wilting2018}. Lastly, susceptibility and the Fano factor  (100-ms windows) were found to peak slightly above $\sigma=1$ (Fig.~\ref{fig3}F), where activity becomes self-sustained (Fig.~\ref{fig3}E).

\begin{figure}[!h]
\fig{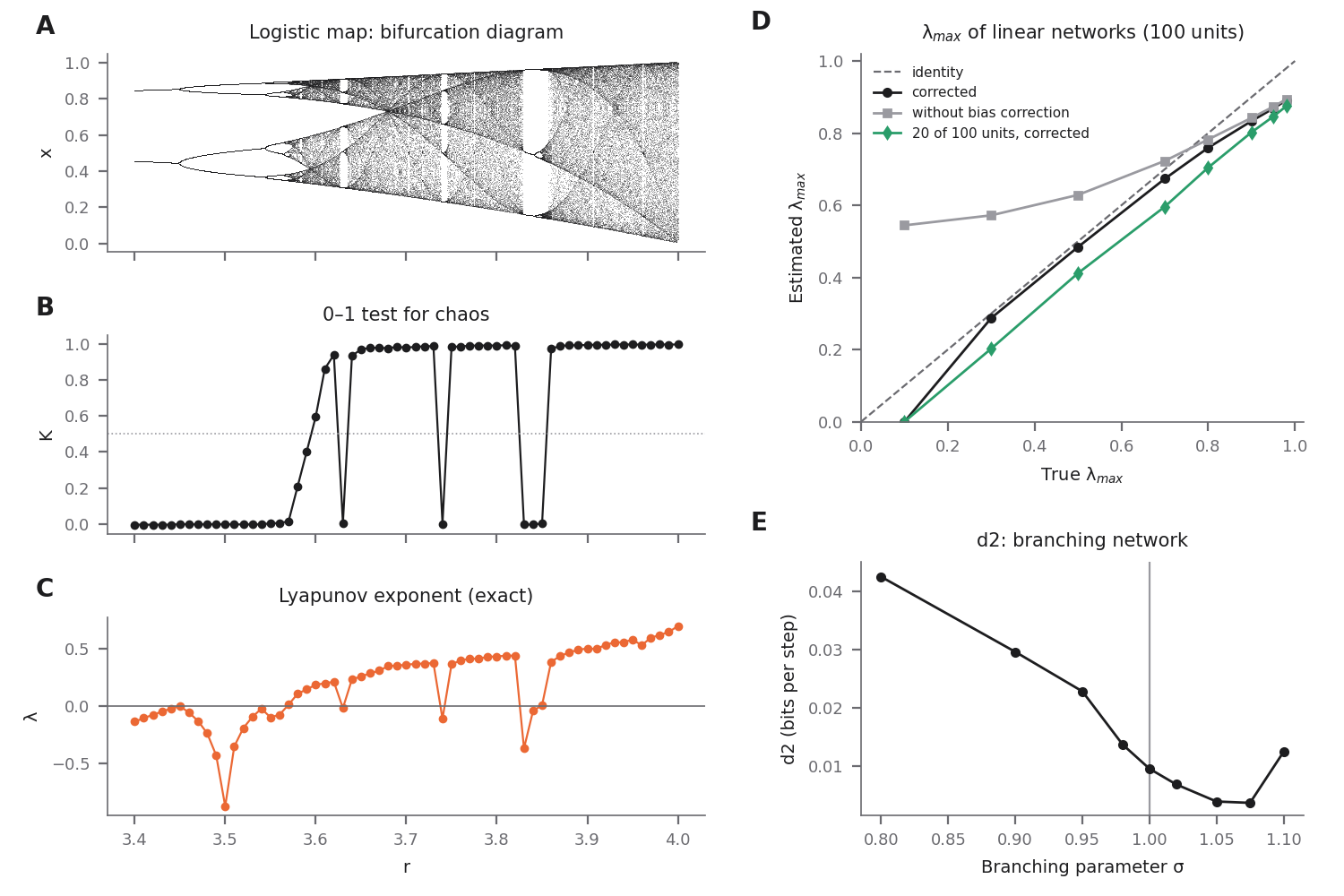}
\caption{\textbf{Edge-of-chaos and stability measures.} A: Bifurcation
diagram of the logistic map $x\leftarrow rx(1-x)$. B: $K$ statistic of the
0-1 test for chaos (2,000 iterates per $r$; dotted, 0.5). C: Exact
Lyapunov exponent. D: $\lambda_{\max}$ estimated from the covariances of
linear networks of 100 units with known largest eigenvalue (100 trials of
1,000 steps), with and without bias correction, and from 20 of the 100
units. E: Distance to criticality $d_2$ (\code{d\_beta}) \cite{sooter2026}
of the population activity of the branching network of Fig~\ref{fig2}
(100,000 steps) for branching parameters 0.8–1.1; AR order 10, maximum
likelihood; error bars, $\pm1$~SE. Gallery examples
\code{plot\_04\_edge\_of\_chaos.py} and
\code{plot\_07\_distance\_to\_criticality.py}.}
\label{fig4}
\end{figure}

The 0-1 chaos test ($K$) was evaluated against the logistic map ($r = 3.4$–$4.0$), the prototypical example of the onset of chaos, by period doubling (Fig.~\ref{fig4}A). The Lyapunov exponent (LE) was also measured in tandem, providing an exact quantification of chaos; an LE above (below) $0$ indicates chaotic (regular) dynamics, and LE$=0$ marks the edge of chaos. $K > 0$ agreed with a positive LE for $97\%$ of values (Fig.~\ref{fig4}A–C), disagreeing only at the edge of a periodic window ($r=3.85$). Importantly, $K$ cannot distinguish the edge of chaos from regular dynamics: it is $0$ for all negative LEs. We evaluated the effect of measurement noise (SD $0.05$) and found that it pushed $K$ of a periodic signal ($r=3.5$) to $0.66$; with Schreiber denoising and min-max downsampling  (\code{chaos\_pipeline}), it stays at 0.05, and a chaotic signal ($r=3.9$) stays at 0.98. 

We tested \code{lambda\_max} on linear networks of 100 units (100 trials of 1,000 steps) with true $\lambda_{max} = 0.1$–$0.98$. With bias correction, estimates were accurate from $0.3$ to $0.7$ but were slightly too low near $1$ (Fig.~\ref{fig4}D). Without bias correction, estimates were only exact near $\lambda_{max} = 0.7$. Subsampling with 20 of the 100 units led to estimates that were about $0.1$ below the true value. The behaviour of \code{lambda\_max} was monotonic, making this analysis particularly suited to comparing conditions. Meanwhile, the function for $d_2$ matched the exact value $\tfrac{1}{2}\log_2[2/(1+a)]$  for an AR(1) model. When tested on a branching network (AR order 10, maximum likelihood), $d_2$ fell from $0.042$ ($\sigma=0.8$) to $0.0095$ ($\sigma=1$) and was lowest at $\sigma=1.05$–$1.075$, where here again network activity became self-sustained and its fluctuations peaked (Fig.~\ref{fig4}E).

\begin{figure}[!h]
\fig{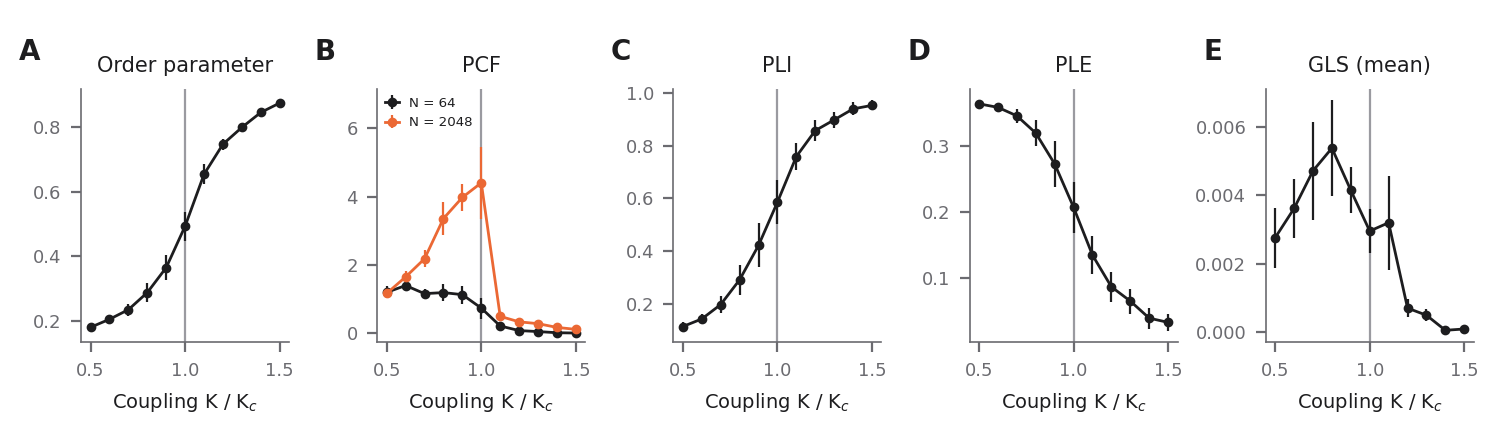}
\caption{\textbf{Edge-of-synchrony measures in the Kuramoto model.} 64
oscillators (natural frequencies $10\pm1$~Hz; 20~s at 250~Hz) for
couplings from 0.5 to 1.5 times the critical coupling $K_c$ of the
infinite network; mean $\pm$ SEM over 8 runs. A: Kuramoto order parameter.
B: Pair correlation function, also for 2,048 oscillators (4 runs).
C: Phase lag index. D: Phase lag entropy ($m=3$, $\tau=1$). E: Global
lability of synchronization (phase relationships averaged over 0.67-s
windows; locked pairs compared 1~s apart), on 16 oscillators. Gallery
example \code{plot\_06\_synchrony.py}.}
\label{fig5}
\end{figure}

The edge-of-synchrony measures were evaluated on the Kuramoto model (64 oscillators, natural frequencies $10\pm1$~Hz, 20~s at 250~Hz, 8 runs; $K/K_c=0.5$–$1.5$; GLS was run on 16 oscillators). The Kuramoto order parameter, PLI and phase lag entropy (PLE) behaved similarly, tracking the degree of synchronization (inversely for PLE) but showing no peak at the critical value $K_c$ (Fig.~\ref{fig5}A,C,D). The PCF failed to show a peak at criticality for networks of 64 oscillators, but shows a pronounced peak for an expanded network of 2,048 oscillators (Fig.~\ref{fig5}B). GLS shows a broad maximum at $0.8 K_c$ and is near zero above $1.2 K_c$.

\begin{figure}[!h]
\fig{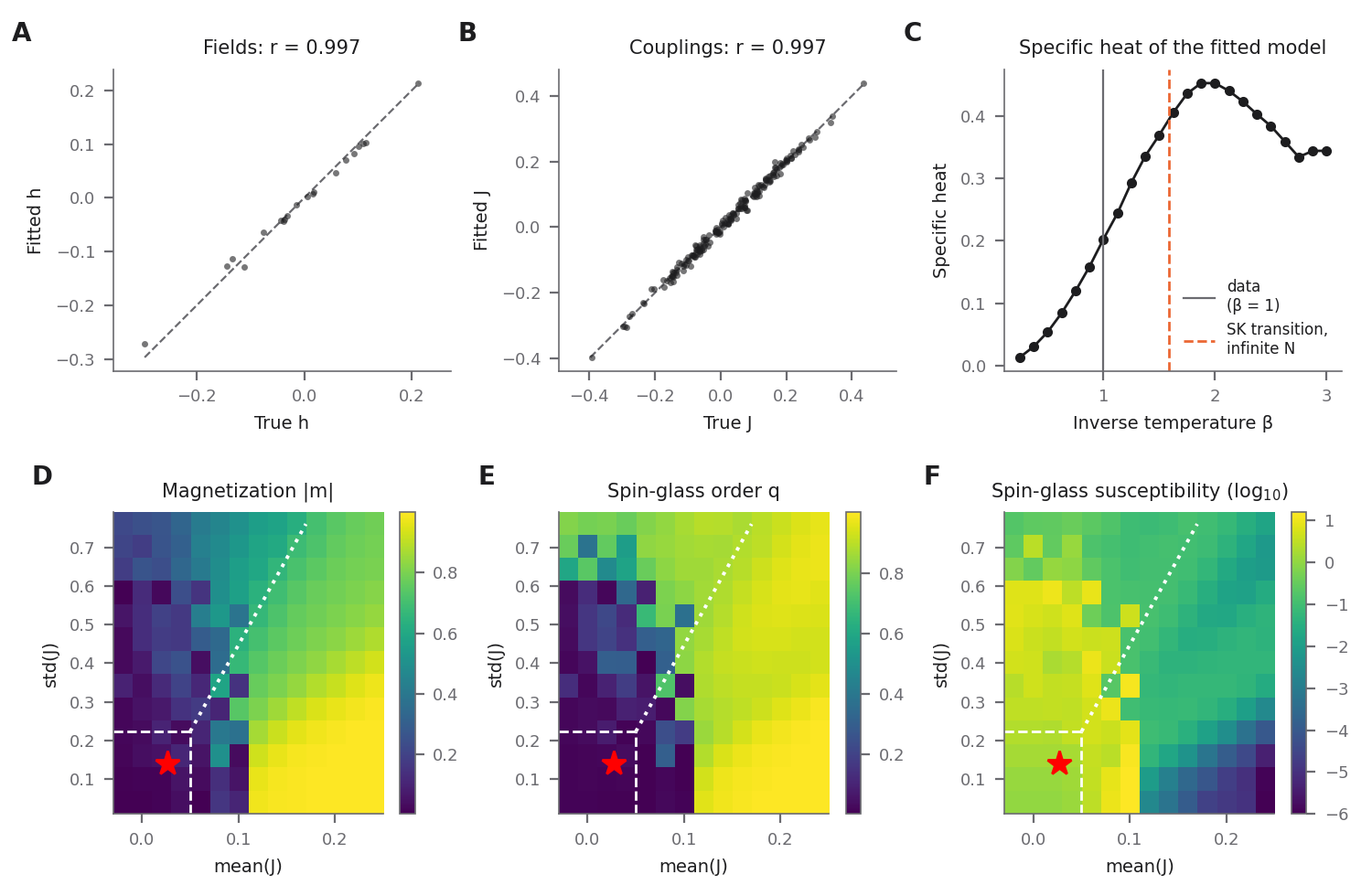}
\caption{\textbf{Ising model fitting and phase diagrams.} Samples (20
channels, 20,000 samples) from a model with random
couplings (\code{models.ising\_samples}). A,B: Fields and couplings fitted
by pseudo-likelihood (\code{fit\_pmem}) against the true values; dashed,
identity. C: Specific heat of the fitted model simulated at a range of
inverse temperatures $\beta$; solid line, the data ($\beta=1$); dashed, the
transition of the infinite SK model with the same couplings. D–F: Phase
diagram as a function of the mean and SD of the couplings
(\code{sk\_diagram}, Metropolis sampling): magnetization, spin-glass order
parameter and spin-glass susceptibility. Red star, the fitted model; white
lines, phase boundaries of the infinite SK model without fields. Gallery
example \code{plot\_05\_ising.py}.}
\label{fig6}
\end{figure}

Lastly, the Ising code was tested on data sampled from an Ising model (20 units, random all-to-all couplings with mean $0.5/N$ and SD $0.6/ \sqrt{N}$, fields $\mathcal{N}(0, 0.1)$, 20,000 samples, $\beta=1$). Pseudo-likelihood estimation with \code{fit\_pmem} recovered all fields and couplings (Pearson's $r = 0.997$ for both; Fig.~\ref{fig6}A,B). Likewise, \code{fit\_beta} recovered the temperature ($0.50$ and $1.51$ for true values $0.5$ and $1.5$, respectively). The heat capacity was calculated for a range of inverse temperatures $\beta$ of the fitted model, and it peaked at $\beta=1.88$, slightly above the analytical value for an infinite-range (Sherrington-Kirkpatrick, SK) model ($\beta = 1.59$) \cite{sherrington1975}. The fitted model is thus located in the paramagnetic phase, below the critical temperature. The phase diagrams obtained with \code{sk\_diagram} correctly shows the three phases: paramagnetic ($m = 0, q = 0$), ferromagnetic ($m=1, q=1$) and spin glass ($m=0, q=1$) (Fig.~\ref{fig6}D,E), with high spin-glass susceptibility marking the phase transitions (Fig.~\ref{fig6}F). From these phase diagrams, we see that the fitted model is located in the paramagnetic phase, in agreement with the heat capacity curve. 

\subsection*{Reliability of the deviation from criticality coefficient}\label{sec:dcc}

\begin{figure}[!h]
\fig{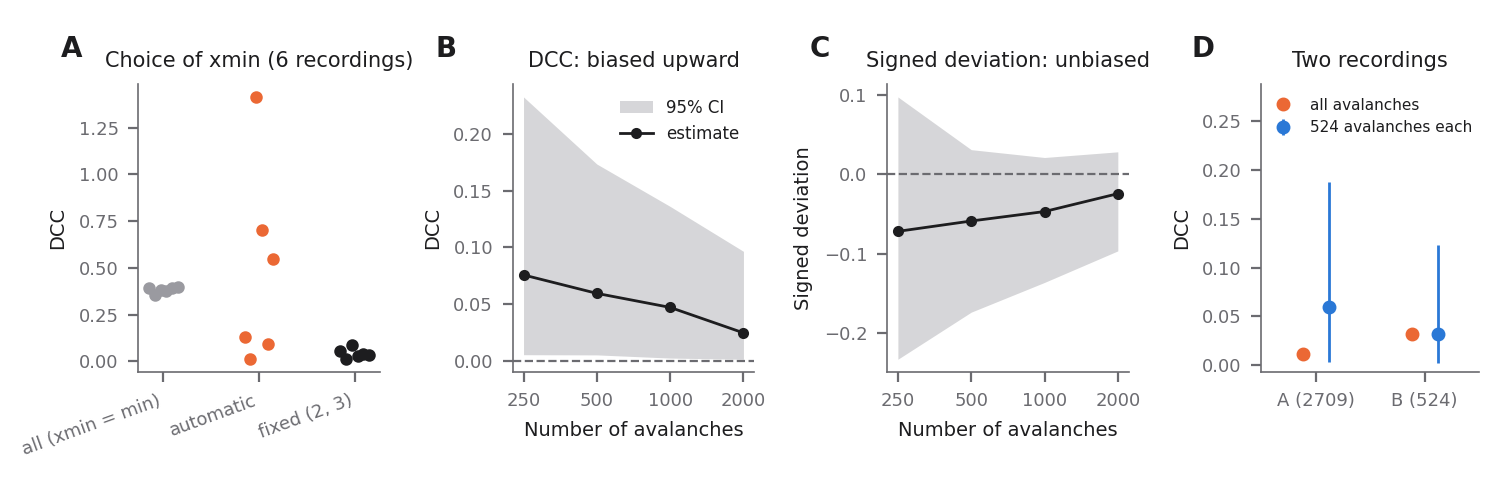}
\caption{\textbf{Reliability of the DCC.} Simulations of the critical
branching network of Fig~\ref{fig2}. A: DCC of six recordings of the same
system, with the power laws fitted from the smallest value, from
automatically chosen lower bounds, or from fixed bounds (sizes $\geq2$,
durations $\geq3$ bins). B,C: DCC and signed deviation estimated from
random subsets of 250–2,000 avalanches of one recording, with fixed
bounds; shading, 95\% bootstrap CI (200 resamples). D: DCC of two
recordings of the same system of different lengths, with all their
avalanches and with both subsampled to the smaller count
(\code{n\_avalanches}; 95\% CI). Gallery example
\code{plot\_02\_dcc\_reliability.py}.}
\label{fig7}
\end{figure}

Some caveats should be noted when measuring the DCC. First, the power-law fitting range should be chosen judiciously, as in many cases, the power-law behaviour only occurs over a portion of the range (this applies not only to DCC but to power-law fits in general). To evaluate the reliability of different fitting range choices, we produced six simulations of the same critical network (2,706–2,794 avalanches each) and calculated DCC using either (i) all avalanches (\code{xmin='min'}), (ii) automatic $x_{min}$ (\code{xmin=None}) or (iii) a fixed range (sizes $\geq2$, durations $\geq3$) (Fig.~\ref{fig7}A). Using all avalanches largely overestimated the DCC, and automatic ranges gave unbiased but highly variable results. The fixed range, excluding the smallest avalanches, gave the most reliable and accurate results. Note that these lower bounds (sizes $\geq2$ and durations $\geq3$) are specific to this particular network, and should be determined on a case-by-case basis by visually examining the size and duration distributions. 

Next, the DCC is an absolute value \cite{ma2019}, so errors can only increase it. For this reason, the DCC is always inflated, and confidence intervals will never include the critical value $0$. We show this by subsampling different numbers of avalanches from a same critical recording (Fig.~\ref{fig7}B). While the estimate gets closer to the true value with greater sample size, the confidence interval always stays above $0$. By keeping the sign of the DCC (by eschewing the absolute value step), the bias is reduced and the confidence intervals contain the critical value at every sample size (Fig.~\ref{fig7}C). 

Lastly, the DCC (absolute-valued) is sensitive to the recording length, for the same reason that its error can only increase. We compared 300-s and 60-s recordings of a same system, yielding 2,709 and 524 avalanches and DCCs of $0.011$ and $0.032$, respectively (Fig.~\ref{fig7}D). The DCC is biased upward with fewer avalanches, so the recordings differ in bias as well as noise. Recalculating the DCC using only 524 avalanches in each recording (using the \code{n\_avalanches} argument in \code{estimate\_dcc}, with bootstrapping), the difference in bias is removed and the confidence intervals show no evidence of a difference.

\subsection*{Application: spontaneous spiking activity}

To show how the measures behave on real recordings, we first applied \eop to a public dataset of spike recordings in mice (eight-probe Neuropixels, spontaneous activity, three mice: Krebs, 1462 units, 21.7 min; Waksman, 2688 units, 41.4 min; Robbins, 2296 units, 37.1 min)  \cite{stringer2019, stringer2019data}.  Many of the criticality metrics in \eop were first developed for spike recordings (e.g. DCC \cite{ma2019}, shape collapse \cite{friedman2012}, $\lambda_{max}$ \cite{dahmen2019} and $d_2$ \cite{sooter2026}), thus providing a good first showcase of their performance. The next two sections are meant as a demonstration of the workflow rather than hypothesis testing. All $p$ values are uncorrected and descriptive.

\begin{figure}[!htbp]
\fig{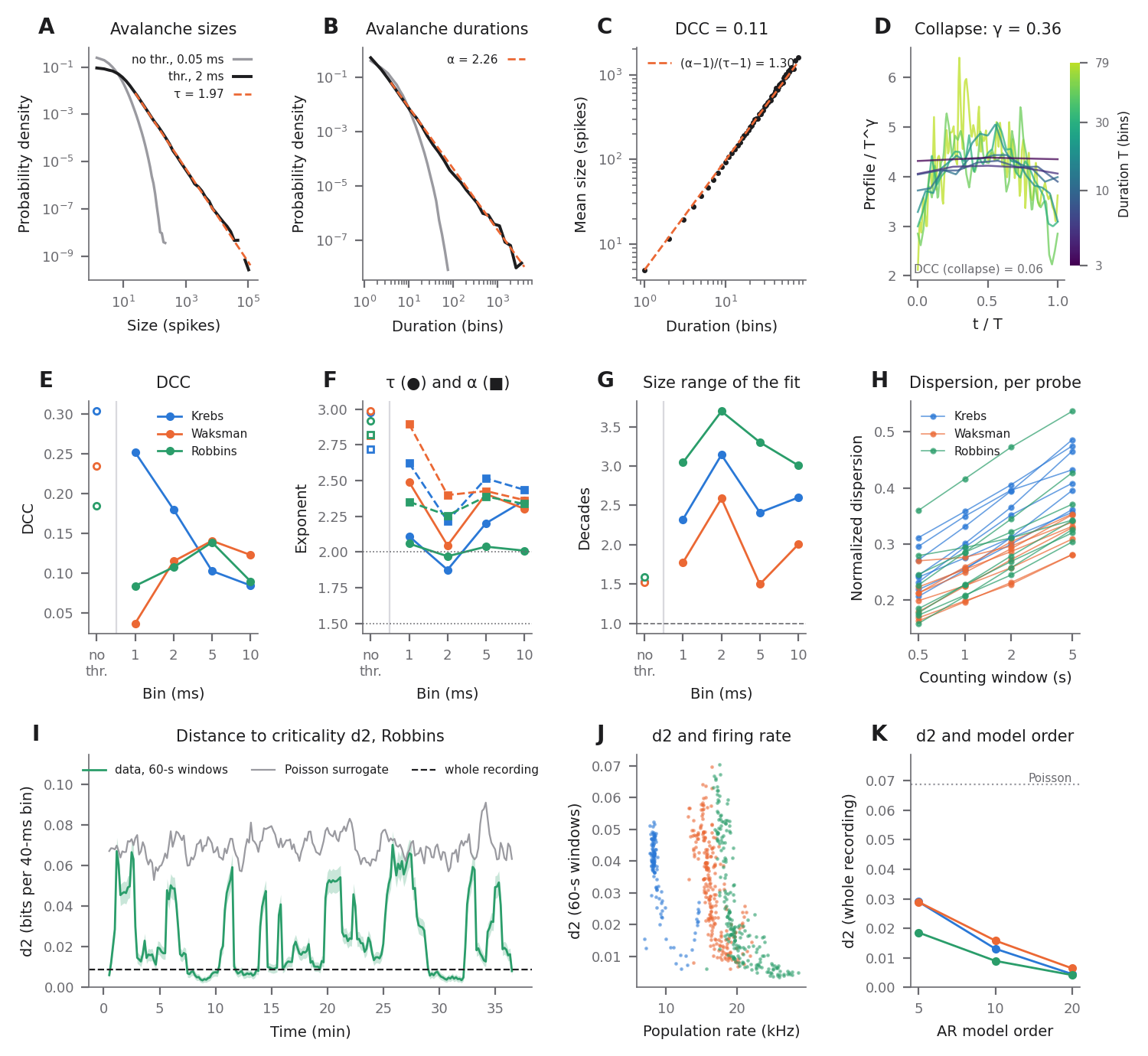}
\caption{\textbf{Avalanches, covariance dispersion and $d_2$ in spontaneous spiking activity.} Neuropixels recordings from three mice
\cite{stringer2019,stringer2019data}; all units pooled.
A--D: mouse Robbins. A: Avalanche size distributions with the conventional
definition (no threshold; bin = mean inter-spike interval, 0.05~ms; grey)
and with the population count thresholded at its median (2-ms bins;
black); orange: power law fitted over the automatically chosen range.
B: Duration distributions, as in A. C: Mean size as a function of
duration (thresholded avalanches); orange: slope predicted from the size
and duration exponents, $(\alpha-1)/(\tau-1)$. D: Average avalanche
profiles of 8 durations (3–79 bins, colour), rescaled by $T^{\gamma}$ with
the fitted $\gamma$; DCC$_{collapse}$: $|\gamma+1-(\alpha-1)/(\tau-1)|$.
E--G: All mice (colours), for the conventional definition (open symbols,
``no thr.'') and the thresholded one at 1, 2, 5 and 10-ms bins.
E: Deviation from criticality coefficient. F: Size ($\tau$, circles) and
duration ($\alpha$, squares) exponents; dotted lines, mean-field values
1.5 and 2. G: Decades spanned by the fitted size range; dashed line, one
decade. H: Normalized dispersion of spike-count covariances for each probe
(units with rate $\geq0.5$~Hz), for counting windows of 0.5--5~s.
I--K: Distance to criticality $d_2$ of the population spike count (all
units; 40-ms bins; AR order 10) \cite{sooter2026}. I: Mouse Robbins, 60-s
windows every 10~s (maximum likelihood; shading, $\pm1$~SE), one
rate-matched Poisson surrogate (grey) and the whole recording (dashed).
J: $d_2$ in 60-s windows against the population firing rate, all mice
(colours as in E). K: $d_2$ of the whole recording against the AR model
order; dotted line, Poisson surrogates.}
\label{fig8}
\end{figure}

For avalanche analyses, two definitions of avalanches were used: (i) conventional bins, set to the mean inter-spike interval of the pooled spikes (0.05-0.11 ms), and where an avalanche is a run of non-empty bins \cite{beggs2003}; and (ii) thresholded bins of 1, 2, 5 and 10 ms, where an avalanche is an excursion of the population count above its median, using the optional argument (\code{pop\_threshold='median'} (median 8–191 spikes per bin depending on the mouse and bin) and the size is the number of spikes above the median. Power law fitting, DCC and shape collapse analyses were performed with \code{estimate\_dcc} and \code{fit\_shape\_collapse} with automatic ranges. When using the conventional avalanche definition, avalanche statistics were not scale-free, but rather were strongly exponential (Fig.~\ref{fig8}A,B). The reason for this is that the time bin, set by the mean inter-spike interval, was very short ($\leq 0.11$ ms) due to the thousands of recorded units—shorter than the time it takes for spikes to affect one another. As a result, successive bins are nearly independent, and the event time series becomes a Poisson process driven by chance. Zooming out slightly to a 2-ms time bin, using the thresholded avalanche definition, reveals the strong power law behaviour over 2.6–3.7 decades of sizes and 1.9–3.0 decades of durations (Fig.~\ref{fig8}A–C, E–G). Using the thresholded avalanche fits with 2-ms time bins, the DCC was between 0.11 and 0.18. DCC was variable for shorter bins, but appeared to stabilize at $\geq2$ ms (Fig.~\ref{fig8}E). Similarly, fitted exponents were inflated with $< 2$ ms bins, but varied little between 2 and 10 ms (Fig.~\ref{fig8}F). Avalanches adopted a parabolic shape that collapsed with an exponent $\gamma = 0.29$–$0.36$ and a DCC$_{collapse} = 0.045$–$0.082$ (Fig.~\ref{fig8}D). 

Next, we estimated the distance to instability with $\lambda_{max}$ (\code{lambda\_max}), per probe (44–549 units with rate $\geq0.5$~Hz; counts in 0.1-s bins; $N=10^4$). $N$, the size of the sampled network, is unknown; we used $10^4$ for illustration, so absolute values of $\lambda_{max}$ depend on this choice and only comparisons at fixed $N$ are meaningful. $\lambda_{max}$ was 0.968–0.986 with 0.5-s windows and 0.982–0.991 with 5-s windows. Covariance dispersion $\Delta$ rose with the window length (Fig~\ref{fig8}H), consistent with slow critical fluctuations.

As a last spiking analysis, we calculated $d_2$ using \code{d\_beta} with AR order 10. The input was the population spike count time series (all units) in 40-ms time bins, following \cite{sooter2026}. For whole recordings, $d_2=0.0131$, $0.0159$ and $0.0090$ bits per bin (Krebs, Waksman, Robbins; maximum-likelihood SE $0.0004$–$0.0006$), against $0.068$–$0.069$ for rate-matched Poisson counts (10 surrogates per mouse). Computed over 60-s windows with a 10-s step, $d_2$ switched between about 0.01 and 0.05 over minutes (median 0.040, 0.031, 0.018; median SE 0.003–0.005), and was lower in windows with a higher population rate (Spearman $\rho=-0.58$, $-0.76$, $-0.87$; Fig~\ref{fig8}I,J). Whole-recording values were lower than nearly all windows, emphasizing that $d_2$ should be compared only between windows of equal length. AR model orders of 5, 10 and 20 gave $d_2 =  0.019$–$0.029$, $0.009$–$0.016$ and $0.004$–$0.007$ (Fig~\ref{fig8}K), while the bin (10–100~ms) mattered less.

\subsection*{Application: EEG under propofol sedation}

Next, we show how \eop's tools perform on an EEG dataset of propofol sedation \cite{chennu2016}. Twenty healthy volunteers were recorded at rest at four levels: before sedation (baseline), at two target concentrations of propofol (mild and moderate), and after the infusion was stopped (recovery). We used the data as distributed: 91 channels at 250~Hz, filtered at 0.5--45~Hz, cleaned, average-referenced and cut into 10-s epochs (25–43 per recording, about 4–7~min). The measured plasma propofol concentration was the predictor (median 0, 438, 803 and 276~ng/mL at the four levels). Following Chennu et al., we split the subjects by behaviour: in seven, the hit rate on an auditory discrimination task fell at moderate sedation (drowsy); in thirteen it did not (responsive). 

Avalanche detection used a same threshold for all 80 recordings, where the pooled amplitude distribution departs from a Gaussian (\code{gaussian\_threshold, tol = 2}), yielding 2.8 SD. With a 16-ms (4-sample) time bin, a per-recording median of 3,194 avalanches were detected. The 0–1 chaos test $K$ was run on signal low-passed at 4 Hz after Schreiber denoising, following \cite{maschke2024critical}. PLI, PLE, PCF and GLS were measured in the alpha band (8–13 Hz). We also measured the branching ratio $\sigma$, susceptibility $\chi$ and normalized covariance dispersion $\Delta$. For context, the criticality literature predicts a propofol-induced increase in $K$ (0–1 chaos test) \cite{toker2022}, and propofol-induced decreases in the branching ratio \cite{varley2020, scott2014, bellay2015}, PLI and PLE \cite{ki2019,lee2017} and greater stability \cite{solovey2015, alonso2014}, which would predict a lower $\Delta$. For each criticality measure, we z-scored the values over all 80 recordings and fitted a linear mixed model with plasma propofol concentration (per 100 ng/mL) as a fixed effect and a random intercept per subject (REML; \code{statsmodels}). The slope $\beta$ is the change in the measure, in standard deviations, per 100 ng/mL of propofol; we tested it against zero with a Wald $z$-test.

\begin{figure}[!htbp]
\fig{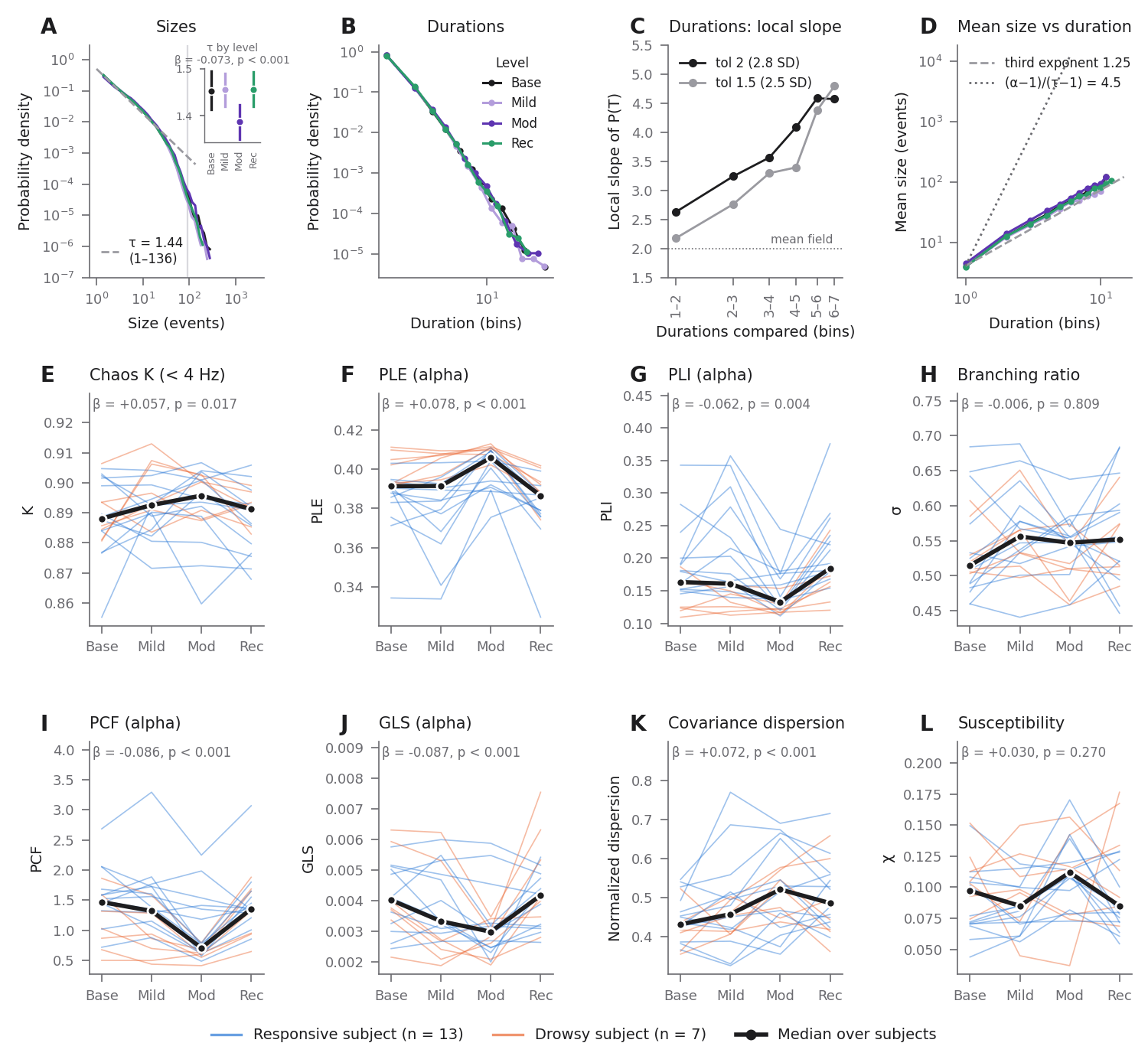}
\caption{\textbf{Criticality measures across propofol sedation.}
EEG from 20 healthy volunteers at baseline (Base), mild (Mild) and moderate
(Mod) sedation and recovery (Rec) \cite{chennu2016}. E–L: Thin lines, individual
subjects, coloured by whether they became behaviourally impaired at moderate
sedation (drowsy, $n=7$) or not (responsive, $n=13$); thick line: median.
$\beta$: slope of a linear mixed model of the measure ($z$-scored) on the
measured plasma propofol concentration, in SD per 100~ng/mL, with a random
intercept per subject; uncorrected $p$.
A--D, H, L: Avalanches with one Gaussian threshold for all recordings (2.8~SD, tol=2) and 16-ms bins. A--D: all subjects pooled by sedation level.
A: Sizes; dashed, $\tau$ fitted from 1 to 136 events ($1.5\times$ the
number of channels) on all levels pooled; grey line, 91 channels. Inset:
$\tau$ by level (avalanches pooled by level and matched in number; 95\%
CI, paired bootstrap over subjects) and the mixed-model slope of the
per-recording $\tau$. B: Durations.
C: Local slope of the duration distribution between successive
durations (all levels pooled; durations with at least 100 avalanches),
for \code{tol} = 2 and 1.5; a power law would give a constant slope (dotted line).
D: Mean size against duration; dashed, third exponent fitted over 1--15
bins; dotted, slope $(\alpha-1)/(\tau-1)$ predicted from the fitted
exponents.
E: 0--1 chaos test statistic $K$ of the $<4$~Hz signal.
F: Phase lag entropy, 8--13~Hz. G: Phase lag index, 8--13~Hz.
H: Branching ratio $\sigma$. I: Pair correlation function,
8--13~Hz. J: Global lability of synchronization, 8--13~Hz.
K: Normalized covariance dispersion. L: Susceptibility $\chi$.}
\label{fig9}
\end{figure}

Avalanche sizes showed power-law behaviour over 2.1 decades across all propofol levels (Fig.~\ref{fig9}A), and the exponent $\tau$ decreased with propofol concentration ($\beta=-0.073$, SE $= 0.020$, $z=-3.58$, $p<0.001$; Fig.~\ref{fig9}A, inset). However, the duration distribution deviated from a power-law, instead displaying an exponential falloff (Fig.~\ref{fig9}B), with the local slope increasing between bin durations 1 and 7, from 2.2 to 4.8 at \code{tol=1.5}, and  from 2.6 to 4.6 at \code{tol=2} (Fig.~\ref{fig9}C). The violation of the assumption of power-law behaviour precludes fitting an exponent $\alpha$, and along with it, the calculation of DCC and DCC$_{collapse}$. Nonetheless, \code{fit\_powerlaw} still yields an exponent $\alpha$, and if we use this value in conjunction with $\tau$ and the third exponent to compute the DCC, we get DCC $\approx 3$ (Fig.~\ref{fig9}D), which is so large as to be uninterpretable. These results stress two points: (i) avalanche duration distributions are still a challenge to obtain in M/EEG, though some improvement of the behaviour seems possible, for instance by using a wider bandpass filter as in \cite{jannesari2020stability}; and (ii) fitting of avalanche exponents and calculation of the DCC should only be done after first verifying that the distributions obey a power law over at least one decade (preferably 2).

As for the other measures, $K$ increased with propofol concentration ($\beta=+0.057$ SD per 100 ng/mL, SE $= 0.024$, $z=2.39$, $p=0.017$; Fig.~\ref{fig9}E), as did PLE ($\beta=+0.078$, SE $= 0.021$, $z=3.66$, $p<0.001$; Fig.~\ref{fig9}F) and covariance dispersion $\Delta$ ($\beta=+0.072$, SE $= 0.021$, $z=3.44$, $p<0.001$; Fig.~\ref{fig9}K). Meanwhile, higher propofol concentration was associated with decreases in PLI, PCF, and GLS (PLI: $\beta=-0.062$, SE $= 0.022$, $z=-2.88$, $p=0.004$; PCF: $\beta=-0.086$, SE $= 0.018$, $z=-4.79$, $p<0.001$; GLS: $\beta=-0.087$, SE $= 0.021$, $z=-4.21$, $p<0.001$; Fig.~\ref{fig9}G, I, J). The branching ratio $\sigma$ and susceptibility $\chi$ did not show significant change ($\sigma$:  $\beta=-0.006$, SE 0.023, $z=-0.24$, $p=0.81$; $\chi$: $\beta=+0.030$, SE 0.027, $z=1.10$, $p=0.27$; Fig.~\ref{fig9}H, L). No measure differed between drowsy and responsive subjects in its change from baseline to moderate sedation (Mann-Whitney $p \leq 0.13$). 

\section*{Availability and future directions}

\eop is available on PyPI (\code{pip install edgeofpy}) and is released under the Apache-2.0 license. Python version $\geq$3.10 is required. The source code is on GitHub (\url{https://github.com/jnobyrne/edgeofpy}) and version 1.0.0 is archived on Zenodo \cite{obyrne2026edgeofpy}.  The documentation is on Read the Docs, including a user guide, API reference and a gallery of worked examples (\url{https://edgeofpy.readthedocs.io}). The code that runs the analyses and generates the figures of this paper is available at https://github.com/jnobyrne/edgeofpy-paper and on Zenodo \cite{obyrne2026paper}, and both are provided as \nameref{S1_File}. 


Practical recommendations for choosing among the measures and their settings are summarized in Table~\ref{tab:reco}. We plan to continue adding new measures to \eop, such as oscillatory envelope-based measures for M/EEG. Contributions are welcome via GitHub issues and pull requests. We hope that \eop will facilitate the rigorous and reproducible study of diverse types of criticality in the brain, and elsewhere as well. Although \eop was designed with the brain in mind, so to speak, its minimalist design makes it suitable for studying any system that can be represented in a NumPy array. 

\begin{table}[!ht]
\centering
\caption{\textbf{Practical recommendations for avalanche analysis with
\eop.}}
\label{tab:reco}
\begin{tabular}{p{0.22\linewidth}p{0.70\linewidth}}
\hline
Step & Recommendation \\
\hline
Event threshold & Use \code{gaussian\_threshold}; to compare
recordings, compute one threshold from all of them; check the fit with
\code{plot\_gaussian\_threshold}; report \code{tol} \cite{shriki2013}. \\
Time bin & Report results over a range of bins; for spikes and
population signals, bins of several milliseconds or more
\cite{beggs2003,fontenele2024}. \\
Avalanche definition (spikes) & In large populations, threshold the
population count (\code{pop\_threshold}) rather than using runs of
non-empty bins. \\
Size fitting range & Sensor arrays: from 1 to about $1.5N$ channels
\cite{shriki2013}; spikes and models: automatic $x_{\min}$, checked with
\code{xmin\_sensitivity} \cite{clauset2009}. \\
Comparing recordings & Same fitting ranges and the same number of
avalanches (\code{n\_avalanches}) for all; use the signed deviation and
its CI (Fig~\ref{fig7}).\\
Range span & At least one decade and a few hundred avalanches in each
fitted range; \eop warns otherwise. \\
Durations and DCC & On sensor data, check that durations span at least a
decade before interpreting $\alpha$ or the DCC. \\
Shape collapse & Inspect the profiles; compare $\gamma+1$ with
$(\alpha-1)/(\tau-1)$, not with the third exponent.\\
Distance to criticality ($d_2$) & Use the same AR model order, time bin
and window length for all comparisons: $d_2$ falls with the order and with longer windows \cite{sooter2026}.\\
\hline
\end{tabular}
\end{table}

\section*{Supporting information}

\paragraph*{S1 File.}
\label{S1_File}
{\bf Source code, documentation and test data.} edgeofpy 1.0.0 (source, tests, documentation and gallery examples) and the code and computed results that reproduce all figures of this paper, with installation and test instructions (README.txt).

\section*{Acknowledgments}

J.O'B. was supported by the Fonds de Recherche du Québec – Santé (FRQS), the Canadian Institutes of Health Research (CIHR) and the Foundational Questions Institute (FQxI).  K.J. was supported by funding from the Canada Research Chairs (950-232368) program and a Discovery Grant from the Natural Sciences and Engineering Research Council of Canada (2021-03426). AI assistance disclosure: an AI coding assistant (Claude, Anthropic) was used for code review, tests, documentation and figures; the authors wrote the text and verified all content, and take full responsibility for the work.

\section*{Author contributions}

J.O'B.: Conceptualization, Formal Analysis, Investigation, Methodology, Software, Visualization, Writing – Original Draft Preparations. 
K.J.: Funding Acquisition, Supervision, Writing – Review \& Editing.


\bibliography{refs}

\end{document}